\documentclass[aps,prb,reprint,superscriptaddress,amsmath,amssymb]{revtex4-2}

\usepackage{newtxtext,newtxmath}
\usepackage{graphicx}
\usepackage{dcolumn}
\usepackage{bm}
\usepackage{microtype}
\usepackage{hyperref}
\usepackage{xcolor}

\hypersetup{
    colorlinks=true,
    linkcolor=blue,
    citecolor=blue,
    urlcolor=blue
}

\makeatletter
\g@addto@macro\appendix{%
  \def\@seccntformat#1{APPENDIX~\csname the#1\endcsname:\ }%
}
\makeatother

\begin{document}

\title{Finite-difference implementation of the harmonically mapped averaging method: A force- and hessian-free approach}

\author{Sabry G. Moustafa}
\email[Electronic mail: ]{smoustafa@una.edu}
\affiliation{Department of Engineering and Industrial Professions, University of North Alabama, Florence, Alabama 35632, USA}

\begin{abstract}
We present a finite-difference (FD) implementation of the harmonically mapped averaging (FD-HMA) approach for evaluating bulk thermodynamic properties of classical crystals, namely, the energy, $U$, pressure $P$, isochoric heat capacity $C_V$, isothermal bulk modulus $B_T$, and thermal pressure coefficient $\gamma_V$. The method evaluates the material derivatives of the instantaneous potential energy with respect to temperature and volume using central finite differences of two perturbed states, with atomic coordinates mapped according to the Einstein quasi-harmonic crystal model. This formulation avoids explicit force and Hessian calculations in evaluating the thermodynamic estimators required by the original HMA approach. We demonstrate the method using both pairwise Lennard-Jones (LJ) and many-body embedded-atom method (EAM) interaction models. For both models, FD-HMA results show excellent agreement with those obtained using standard HMA over a wide temperature range, with discrepancies below $0.1\%$ of the corresponding statistical uncertainties. The FD-HMA estimators offer reduction in statistical uncertainties by factors of approximately $3$--$1000$ compared with conventional ensemble averaging. These findings establish FD-HMA as an accurate and versatile alternative to analytical HMA, with potential applicability to a broad range of energy-based simulation frameworks, including complex interatomic potentials and first-principles approaches.
\end{abstract}

\maketitle

\section{INTRODUCTION}
The primary bulk thermodynamic properties of materials often considered are the internal energy, \(U\), and pressure, \(P\), together with their derivatives: the isochoric heat capacity, \(C_V\); isothermal bulk modulus, \(B_T\); and isochoric thermal pressure coefficient, \(\gamma_V\), defined as\cite{mcquarrie}
\begin{subequations}
\label{eq:thermo_properties}
\begin{align}
C_V &\equiv \left(\frac{\partial U}{\partial T}\right)_V,\\
B_T &\equiv -V\left(\frac{\partial P}{\partial V}\right)_T,\\
\gamma_V &\equiv \left(\frac{\partial P}{\partial T}\right)_V.
\end{align}
\end{subequations}
Here, the subscripts $V$ and $T$ indicate that the derivatives are taken at constant volume and constant temperature, respectively. The corresponding kinetic contributions for a classical system of $N$ particles are: $U_{\rm kin}=\frac{3}{2}Nk_{\rm B}T$, $P_{\rm kin}=0$, $C_{V,\rm kin}=\frac{3}{2}Nk_{\rm B}$, $B_{T,\rm kin}=0$, and $\gamma_{V,\rm kin}=0$.

The configurational contributions to these properties can be expressed in terms of the first and second derivatives of the dimensionless configurational Helmholtz free energy, $A$, where\cite{mcquarrie}
\begin{equation}
\label{eq:FE}
\beta A(\beta,V) = -\ln \int e^{-\beta U({\bf x})}\,{\rm d}{\bf x},
\end{equation}
with \(\beta=1/k_{\rm B}T\), \(k_{\rm B}\) denoting the Boltzmann constant, and \(U({\bf x})\) representing the intermolecular potential energy as a function of the atomic coordinates, collectively denoted by ${\bf x}$. Throughout this work, $U({\bf x})$ denotes the potential energy, whereas $U$ without an explicit coordinate argument denotes the internal energy.

The resulting expressions for the \textit{configurational} contributions are
\begin{subequations}
\label{eq:props}
\begin{align}
U &= \left.
\frac{1}{\beta} \; \frac{\partial \beta A}{\partial \epsilon_{\beta}}
\right|_{0}, \\
P &= -\frac{1}{\beta V} \; 
\left.
\frac{\partial \beta A}{\partial \epsilon_V}
\right|_{0}, \\
C_V &= -k_{\rm B}\;
\left.
\frac{\partial^2 \beta A}{\partial \epsilon_{\beta}^2}
\right|_{0}, \\
B_T &= \frac{1}{\beta V} \;
\left.
\frac{\partial^2 \beta A}{\partial \epsilon_V^2}
\right|_{0}, \\
\gamma_V &= \frac{P}{T} +
\left.
\frac{k_{\rm B}}{V} \; \frac{\partial^2 \beta A}
{\partial \epsilon_{\beta}\partial \epsilon_V}
\right|_{0}.
\end{align}
\end{subequations}
Here, \(\epsilon_\beta\) and \(\epsilon_V\) are dimensionless perturbation variables associated with the inverse temperature and volume, respectively, defined as
\begin{equation}
\epsilon_\beta \equiv \frac{\beta'-\beta}{\beta},
\qquad
\epsilon_V \equiv \frac{V'-V}{V},
\end{equation}
where \(\beta\) and \(V\) denote the unperturbed inverse temperature and volume, respectively, and the primed quantities represent their perturbed values. The subscript \(0\) indicates that the derivatives in Eq.~\eqref{eq:props} are evaluated at the unperturbed state, corresponding to \(\epsilon_\beta=\epsilon_V=0\).

In molecular simulations, these thermodynamic properties are typically evaluated by expressing the free-energy derivatives as ensemble averages of configuration-dependent quantities. The coordinate mapping used when taking these derivatives is not unique. In the conventional approach, the coordinates are held fixed when evaluating temperature derivatives  ($U$ and $C_V$), whereas an affine coordinate transformation is applied when evaluating volume derivatives ($P$ and $B_T$). For the mixed derivatives ($\gamma_V$), the corresponding mapping combines the two approaches.

However, the precision of this conventional ensemble-averaging approach is very low, particularly for second-derivative properties ($B_T$, $C_V$, and $\gamma_V$) as shown previously for several models of crystalline systems\cite{moustafa2015v}. An important advance in addressing this limitation is the harmonically mapped averaging (HMA) approach, which achieves substantial variance reduction by incorporating information from the underlying harmonic reference system into the thermodynamic estimators. HMA has been successfully applied to a range of systems, including simple Lennard-Jones (LJ) crystals, embedded-atom model (EAM) metals, and density functional theory (DFT)-based models, demonstrating its applicability to the evaluation of bulk thermodynamic properties across different levels of model complexity.

However, a limitation of the HMA approach is that it requires the analytical evaluation of the total (Lagrangian) derivatives of the instantaneous potential energy, leading to more complex expressions than those of the conventional approach. Moreover, its implementation requires explicit calculations of interatomic forces and the Hessian matrix, which may be computationally demanding or difficult to obtain for complex interatomic potentials such as first-principles approaches.

In this work, we introduce a finite-difference (FD) implementation of the harmonically mapped averaging method (FD-HMA) that eliminates the need for explicit analytical force and Hessian evaluations in the thermodynamic estimators. Instead, the required total derivatives of the instantaneous potential energy are evaluated numerically using central finite differences of the potential energy at appropriately perturbed thermodynamic states, with atomic coordinates mapped according to the Einstein quasi-harmonic crystal model. This approach retains the variance-reduction advantages of HMA while simplifying the evaluation of its thermodynamic estimators. The harmonic reference parameters required by HMA are determined separately through lattice-dynamical calculations. This separation makes FD-HMA particularly attractive for energy-based simulation frameworks in which analytical derivatives may be unavailable or computationally expensive, including complex first-principles approaches.

We demonstrate the accuracy and performance of FD-HMA using both pairwise Lennard-Jones (LJ) and many-body embedded-atom method (EAM) crystal models. By comparing FD-HMA results with those obtained using the original analytical HMA formulation, we assess the accuracy of the finite-difference approximation over a range of temperatures. We further compare the statistical uncertainties of FD-HMA estimators with those obtained using conventional ensemble averaging. The results demonstrate that FD-HMA achieves substantial variance reduction without sacrificing accuracy.

By requiring only potential energy evaluations, FD-HMA provides a practical and versatile alternative to original HMA, with the potential to extend its application to a broader range of interatomic potentials and energy-based simulation frameworks, including first-principles approaches.

The remainder of this paper is organized as follows. Section II presents the theoretical formulation of FD-HMA, including the FD evaluation of the required Lagrangian derivatives, model and simulation details. Section III presents and discusses the results, focusing on the accuracy of FD-HMA relative to original HMA and its variance reduction compared with conventional ensemble averaging. Finally, Section IV summarizes the main findings and conclusions.

\section{METHODS}
\subsection{Mapped ensemble average}
In the generalized mapped-averaging formulation\cite{schultz2016r}, the first and second derivatives of the dimensionless Helmholtz free energy, ${\cal A}\equiv \beta A$, with respect to general perturbations ($\nu$ and $\mu$, which may correspond to $\epsilon_\beta$ or $\epsilon_V$) can be expressed as ensemble averages: 
\begin{subequations}
\label{eq:dAs}
\begin{align}
\frac{\partial {\cal A}}{\partial \nu}
&=
-  \left\langle \nabla \cdot \dot{\bf x}^\nu\right\rangle
+
\left\langle
\frac{D{\cal U}}{D\nu}
\right\rangle , \\
\frac{\partial^2 {\cal A}}{\partial \nu \partial \mu} 
&= -\left\langle \frac{D }{ D \mu}  \nabla \cdot \dot{\bf x}^{\nu} \right\rangle 
+ \left\langle  \frac{D^2 {\cal U}}{D \nu D \mu}  \right\rangle \nonumber \\
&- {\rm Cov}\left( \left[ \frac{\partial {\cal A}}{\partial \nu} \right] , \left[ \frac{\partial {\cal A}}{\partial \mu} \right] \right).
\end{align}
\end{subequations}
Here, ${\cal U}\left({\bf x},\nu,\mu\right)\equiv \beta U\left({\bf x},\nu,\mu\right)$ is the dimensionless potential energy, ${\rm Cov}(a,b)\equiv \left\langle ab\right\rangle-\left\langle a\right\rangle\left\langle b\right\rangle$ is the covariance of $a$ and $b$ variables, and the square brackets represent the instantaneous, configuration-based, property being averaged. The field $\dot{\bf x}^{\nu}\equiv \frac{{\rm d}{\bf x}}{{\rm d}\nu}$ represents the mapping ``velocity'' with respect to the perturbation $\nu$ (analogous to time for a ``true'' velocity).

The operator $\frac{D}{D\nu}$ denotes the Lagrangian (or material) derivative, which is evaluated while the coordinates are mapped according to a prescribed mapping function. Although the resulting instantaneous expressions depend on the choice of mapping, the exact ensemble averages, and hence the free-energy derivatives, are independent of this choice. The choice of mapping, however, influence the statistical precision of the ensemble averages, as discussed in our previous work.

Applying Eqs.~\eqref{eq:dAs} to the thermodynamic derivatives in Eq.~\eqref{eq:props}, using $\epsilon_\beta$ and $\epsilon_V$, gives the following explicit expressions for the configurational contributions:
\begin{subequations}
\label{eq:props_explicit}
\begin{align}
U &= -\frac{1}{\beta}\left\langle \nabla\cdot\dot{\bf x}^{\beta}\right\rangle_{0}
+ \frac{1}{\beta} \left\langle \frac{D\beta U}{D\epsilon_\beta} \right\rangle_{0},
\\
P
&=
\frac{1}{\beta V}
\left\langle \nabla\cdot\dot{\bf x}^{V}\right\rangle_{0}
- \frac{1}{V}
\left\langle
\frac{D U}{D\epsilon_V}
\right\rangle_{0},
\\
\frac{C_V}{k_{\rm B}}
&=
\left\langle
\frac{D}{D\epsilon_\beta}
\nabla\cdot\dot{\bf x}^{\beta}
\right\rangle_{0}
-
\left\langle
\frac{D^2\beta U}{D\epsilon_\beta^2}
\right\rangle_{0} \nonumber \\
&+ \beta^2
{\rm Var}\left(
\left[U\right]
\right),
\\
B_T
&=
-\frac{1}{\beta V}\left\langle
\frac{D}{D\epsilon_V}
\nabla\cdot\dot{\bf x}^{V}
\right\rangle_{0}
+ \frac{1}{V}
\left\langle
\frac{D^2 U}{D\epsilon_V^2}
\right\rangle_{0} \nonumber  \\
&- \beta V \, 
{\rm Var}\left(\left[P\right]\right),
\\
T \gamma_V
&=
P -\frac{1}{\beta V}\left\langle
\frac{D}{D\epsilon_V}
\nabla\cdot\dot{\bf x}^{\beta}
\right\rangle_{0}
+ \frac{1}{\beta V} 
\left\langle
\frac{D^2\beta U}
{D\epsilon_\beta D\epsilon_V}
\right\rangle_{0} \nonumber  \\
&+\beta 
{\rm Cov}\left(
\left[U\right] , \left[P\right]
\right).
\end{align}
\end{subequations}
Here, ${\rm Var}(a)\equiv{\rm Cov}(a,a)$ denotes the variance, and $[U]$ and $[P]$ are the instantaneous configurational estimators of the internal energy and pressure, respectively, defined by the corresponding first-derivative expressions in Eqs.~\eqref{eq:dAs} and~\eqref{eq:props}. The subscript ``0'' indicates that both the ensemble averages and the derivatives are evaluated with respect to the unperturbed system.

\subsection{Finite differences}
The material derivatives of the potential energy in Eqs.~\eqref{eq:props_explicit} are evaluated numerically using central finite-difference (FD)schemes. Using $f$ to denote either $U$ or $\mathcal{U}$, the first and second derivatives with respect to a single perturbation parameter $\nu$ are approximated as
\begin{subequations}
\label{eq:FDU}
\begin{align}
\left.\frac{Df}{D\nu}\right|_{0}
&\approx
\frac{
f({\bf x}_{+},\nu_{+})
-
f({\bf x}_{-},\nu_{-})
}{2\Delta\nu},
\\
\left.\frac{D^2f}{D\nu^2}\right|_{0}
&\approx
\frac{
f({\bf x}_{+},\nu_{+})
-2f({\bf x},\nu)
+f({\bf x}_{-},\nu_{-})
}{\Delta\nu^2}.
\end{align}
The mixed second derivative with respect to two perturbations, $\nu$ and $\mu$, is evaluated using the four-point central FD formula:
\begin{align}
\left.\frac{D^2f}{D\nu D\mu}\right|_{0}
\approx
\frac{1}{4\Delta\nu\Delta\mu}
\big[&
f({\bf x}_{++},\nu_{+},\mu_{+})
-
f({\bf x}_{+-},\nu_{+},\mu_{-}) \nonumber  \\
&-
f({\bf x}_{-+},\nu_{-},\mu_{+})
+
f({\bf x}_{--},\nu_{-},\mu_{-})
\big].
\end{align}
\end{subequations}
Here, $\nu_{\pm}=\nu\pm\Delta\nu$ and $\mu_{\pm}=\mu\pm\Delta\mu$ denote the perturbed values, while ${\bf x}_{\pm}={\bf x}(\nu_{\pm})$ and ${\bf x}_{\pm\pm}={\bf x}(\nu_{\pm},\mu_{\pm})$ denote the corresponding mapped coordinates. All FD evaluations are performed using coordinates generated by the corresponding mapping functions (see below). These schemes have truncation errors of order ${\cal O}(h^2)$. A value of $h=10^{-4}$ for  $\epsilon_\beta$ and $\epsilon_V$ was found to be optimal.

\subsection{Mapping}
To evaluate the ensemble averages in Eqs.~\eqref{eq:props_explicit}, two aspects of the coordinate mapping are required: the mapping velocity, $\dot{\bf x}^{\nu}$, which determines the divergence terms, and the coordinate transformation, ${\bf x}\rightarrow{\bf x}^{\pm}$, which is used to evaluate the energy derivatives through finite differences (Eqs.~\eqref{eq:FDU}). Below, we consider both the conventional (standard) mapping and a harmonic mapping associated with crystalline systems.

\subsubsection{Conventional mapping}
In the conventional mapping, the particle coordinates remain unchanged under variations in $\beta$, whereas volume changes are accommodated through an affine scaling of the coordinates\cite{moustafa2022r},
\begin{align}
{\bf x}(\pm \epsilon_{\beta}) = {\bf x}, \quad {\bf x}(\pm \epsilon_V) = \left(1\pm \epsilon_V\right)^{\frac{1}{3}} {\bf x}, 
\end{align}
where, again, ${\bf x}$ is the initial (unperturbed) coordinates. Hence, the mapping velocities at the unperturbed state are
\begin{align}
\dot {\bf x}^{\beta} = 0, \quad \dot {\bf x}^{V} = \frac{1}{3} {\bf x}.
\end{align}
and, accordingly, $\nabla \cdot \dot {\bf x}^{\beta} = 0 $ and $\nabla \cdot \dot {\bf x}^{V} = N $, and material derivatives vanish. The thermodynamic properties can then be evaluated using Eqs.~\eqref{eq:props} and~\eqref{eq:dAs}, 
\begin{subequations}
\label{eq:props-conv}
\begin{align}
U &= \left\langle U\left({\bf x}\right)\right\rangle, \\
P &=  \rho k_{\rm B}T
- \frac{1}{V} \left\langle \frac{U({\bf x}(+\epsilon_V)) - U({\bf x}(-\epsilon_V))}{2 \epsilon_V}
\right\rangle_0, \\
\frac{C_V}{k_{\rm B}} &= \beta^2  \; {\rm Var} \left(\left[U\right]\right),\\
B_T &= \rho k_{\rm B}T  - \beta V  \; {\rm Var}\left(\left[P\right]\right),\nonumber \\
&+ \frac{1}{V} \left\langle\frac{U({\bf x}(+\epsilon_V))-2U({\bf x})
+ U({\bf x}(-\epsilon_V))}{\Delta \epsilon_V^2} \right\rangle_0 \\
T \gamma_V    &= \rho k_{\rm B} T  + \beta  {\rm Cov}\left(\left[U\right], \left[P\right]\right)
\end{align}
\end{subequations}

\subsubsection{Harmonic mapping}
The harmonically mapped averaging (HMA) method employs a quasi-harmonic Einstein crystal with force constant $k$ to construct the mapping of particle displacements, $\Delta {\bf x}={\bf x}-{\bf R}$, where ${\bf R}$ denotes the lattice-site coordinates. The lattice sites are scaled according to the conventional mapping, as described below. Considering a single Cartesian coordinate (with the same treatment applying independently to all coordinates), the mapping velocity with respect to a general perturbation parameter $\nu$ (e.g., $\epsilon_\beta$ or $\epsilon_V$) is given by\cite{moustafa2022r}
\begin{align}
\label{eq:dxmap}
\Delta \dot{x}^{\nu}=g^\nu\Delta x,
\end{align}
where $g^\nu\equiv -\frac{1}{2}\frac{\partial\ln(\beta'k')}{\partial\nu}$, and $k'\equiv k(\epsilon_V)$ denotes the Einstein-crystal force constant at the perturbed state. Since $k'$ is independent of temperature and $\beta$ is independent of volume, the corresponding mapping coefficients reduce to $g^\beta=-\frac{1}{2}\frac{\partial\ln\beta'}{\partial\epsilon_\beta}$ and $g^V=-\frac{1}{2}\frac{\partial\ln k'}{\partial\epsilon_V}$.

The displacement mapping under simultaneous temperature and volume perturbations is obtained by integrating
\begin{align}
\label{eq1:map}
\int_{\Delta x}^{\Delta x_{+}}\frac{d\Delta x'}{\Delta x'}
&=
\int_0^{\epsilon_\beta}
g^\beta(\epsilon_\beta)\,d\epsilon_\beta
+
\int_0^{\epsilon_V}
g^V(\epsilon_V)\,d\epsilon_V.
\end{align}
Evaluating these integrals analytically gives $\frac{\Delta x_{+}}{\Delta x}=\sqrt{\frac{\beta k}{\beta_{+}k_{+}}}$, where $\beta_+\equiv \beta(1+\epsilon_\beta)$ and $k_{+}\equiv k(+\epsilon_V)$. Thus, direct evaluation of the mapping requires determining $k_{+}$ for each perturbation magnitude.

To avoid this requirement, we approximate $g^V(\epsilon_V)$ by expanding it about the unperturbed state and retaining terms through first order in $\epsilon_V$, such that $g^V(\epsilon_V)\approx g^V+g^{VV}\epsilon_V$. Here, $g^V\equiv-\left.\frac{1}{2}\frac{\partial\ln k'}{\partial\epsilon_V}\right|_{\epsilon_V=0}$ and $g^{VV}\equiv-\left.\frac{1}{2}\frac{\partial^2\ln k'}{\partial\epsilon_V^2}\right|_{\epsilon_V=0}$. Substituting this expansion into Eq.~\eqref{eq1:map} and integrating gives the mapping
\begin{align}
\Delta x_\pm
=
\sqrt{\frac{\beta}{\beta_\pm}}
\exp\left(
\pm g^V\epsilon_V
+\frac{1}{2}g^{VV}\epsilon_V^2
\right)\Delta x.
\end{align}
This approximation requires only the two parameters $g^V$ and $g^{VV}$, irrespective of the perturbation magnitude, and provides a second-order approximation to the logarithm of the volume-dependent mapping. This truncation is sufficient for evaluating derivatives up to second order with respect to $\epsilon_V$, without affecting the order of the truncation error of the finite difference scheme (see Appendix~\eqref{apdx:trunc}).

The lattice sites, on the other hand, are scaled according to the conventional mapping:
\begin{align}
{\bf R}(\pm\epsilon_\beta)&={\bf R},
&
{\bf R}(\pm\epsilon_V)&=
(1\pm\epsilon_V)^{1/3}{\bf R}.
\end{align}
The corresponding mapping velocities are $\dot{\bf R}^{\beta}=0$ and $\dot{\bf R}^{V}=\frac{1}{3}{\bf R}$, respectively. Since the lattice sites are independent of the particle coordinates, their contributions to the coordinate-space divergence vanish. Consequently, the total mapping velocities and their divergences are
\begin{subequations}
\begin{align}
\dot{\bf x}^{\beta} &= g^\beta\Delta{\bf x}
&\to&  \left\langle \nabla\cdot\dot{\bf x}^{\beta}\right\rangle_0=3(N-1)g^\beta, \\
\dot{\bf x}^{V} &= \frac{1}{3}{\bf R}+g^V\Delta{\bf x}
&\to&  \left\langle\nabla\cdot\dot{\bf x}^{V} \right\rangle_0 =3(N-1)g^V,
\end{align}
\end{subequations}
where $g^\beta=-\frac{1}{2}$. The factor $3(N-1)$ accounts for the $3N$ particle coordinates after excluding the three translational degrees of freedom.

Plugging these into Eq.~\eqref{eq:props_explicit},
\begin{subequations}
\begin{align}
U &= \frac{3}{2\beta} (N-1) 
+ \frac{1}{\beta} \left\langle \frac{\beta^{+} U({\bf x}(+\epsilon_{\beta})) - \beta^{-} U({\bf x}(-\epsilon_{\beta}))}{2 \epsilon_\beta}\right\rangle_0, \\
P &= 3\frac{(N-1)}{\beta V}  g^V
- \frac{1}{V} \left\langle \frac{U({\bf x}(+\epsilon_V)) - U({\bf x}(-\epsilon_V))}{2 \epsilon_V}
\right\rangle_0 + P_{\rm CM}, \\
\frac{C_V}{k_{\rm B}} &= \frac{3}{2} (N-1) + \beta^2 {\rm Var}\left(\left[U\right]\right), \nonumber\\
&- \left\langle \frac{\beta^{+} U({\bf x}(+\epsilon_{\beta})) -2 \beta U({\bf x})+ \beta^{-} U({\bf x}(-\epsilon_{\beta}))}{ \epsilon_\beta^2}\right\rangle_0\\
B_T &= - 3 \frac{(N-1)}{\beta V}  g^{VV} - \beta V  \; {\rm Var}\left(\left[P\right]\right) \nonumber \\
&+ \frac{1}{V}\left\langle \frac{U({\bf x}(+\epsilon_V))-2U({\bf x}) + U({\bf x}(-\epsilon_V))}{\epsilon_V^2} \right\rangle_0 
+ B_{\rm CM},\\
 T \gamma_V &= P   + \beta  {\rm Cov}\left(\left[U\right], \left[P\right]\right) \nonumber \\
 & + \frac{k_{\rm B}T}{V} \left\langle \frac{\beta^{+}U({\bf x}(+\epsilon_{\beta},+\epsilon_V))- \beta^{+}U({\bf x}(+\epsilon_{\beta},-\epsilon_V))}{4\epsilon_{\beta}\epsilon_V} \right\rangle_0 \nonumber \\
 &- \frac{k_{\rm B}T}{V} \left\langle \frac{\beta^{-}U({\bf x}(-\epsilon_{\beta},+\epsilon_V))- \beta^{-}U({\bf x}(-\epsilon_{\beta},-\epsilon_V))
}{4\epsilon_{\beta}\epsilon_V} \right\rangle_0
\end{align}
\end{subequations}
where $P_{\rm CM}=B_{\rm CM}=\frac{k_{\rm B} T}{V}$ are the center-of mass contributions.

\subsection{Models}
To assess the applicability of the proposed method to different classes of interatomic interactions, we consider two representative models: the Lennard-Jones (LJ) potential for pairwise interactions and an Embedded Atom Method (EAM) potential for many-body interactions\cite{LREP2007}.

For the LJ system, the total potential energy is expressed as
\begin{eqnarray}
U_{\rm LJ}=4\epsilon_{\textrm {LJ}}\sum_{i<j}\left[\left(\frac{\sigma_{\textrm {LJ}}}{r_{ij}}\right)^{12}-\left(\frac{\sigma_{\textrm {LJ}}}{r_{ij}}\right)^6\right],
\end{eqnarray}
where $r_{ij}$ denotes the distance between particles $i$ and $j$, while $\sigma_{\textrm {LJ}}$ and $\epsilon_{\textrm {LJ}}$ represent the characteristic length and energy scales, respectively. Reduced LJ units are adopted by setting $\sigma_{\textrm {LJ}}=1$ and $\epsilon_{\textrm {LJ}}/k_{\rm B}=1$ in all simulations. The potential is truncated at a cutoff distance of $r_{\rm c}=3.0$.

For EAM, we consider the long-range empirical potential (LREP) model of copper\cite{LREP2007}, whose total energy consists of pairwise and embedding contributions:
\begin{eqnarray}
U_{\rm LREP} = \sum_{i<j} V\left(r_{ij}\right) + \sum_i U_i.
\end{eqnarray}
Here, $V(r_{ij})$ describes the pair interaction, whereas $U_i$ accounts for the many-body contribution associated with atom $i$. The pair potential has the following polynomial form:
\begin{equation} 
V\left(r\right) = \left\{ 
\begin{array}{l l} 
  \left(r-r_{\rm c1}\right)^m \sum_{i=0}^{4} c_i r^i, & \quad  r \leq r_{\rm c1}\\
 0 ,   & \quad  r > r_{\rm c1}
\end{array} 
\right.
\end{equation}

where $r_{\rm c1}$, $m$, and the coefficients $c_0,\ldots,c_4$ are model parameters. The embedding energy is expressed in terms of the local electron charge density, $\rho_i$, as
\begin{eqnarray}
U_i=-\sqrt{\rho_i},
\end{eqnarray}
where $\rho_i$ is obtained by summing the contributions from its neighboring atoms:
\begin{eqnarray}
\rho_i=\sum_{j\neq i}\psi(r_{ij}).
\end{eqnarray}
The contribution of an individual neighbor is described by
\begin{equation} 
\psi\left(r\right) = \left\{ 
\begin{array}{l l} 
  \alpha \left(r-r_{\rm c2}\right)^n \exp\left[-\beta\left(\frac{r}{r_0}-1\right)\right], & \quad  r \leq r_{\rm c2}\\
 0 ,   & \quad  r > r_{\rm c2}
\end{array} 
\right.
\end{equation}
where $\alpha$, $\beta$, $r_0$, $r_{\rm c2}$, and $n$ are adjustable parameters. The numerical values of all LREP parameters used for copper are taken from Ref.~\cite{LREP2007}.

\subsection{Simulation details}
All simulations are performed in the canonical (NVT) ensemble using molecular dynamics (MD), as implemented in the \texttt{ETOMICA} molecular simulation package\cite{schultz2015etomica}. A time step of $\Delta t=5$ fs is used. Temperature is controlled using a massive Andersen thermostat,\cite{andersen1980m} with all atomic velocities independently reassigned every 100 MD steps. Configurations are sampled every 10 steps for ensemble averagings.

For the LJ model, simulations are performed for $10^5$ equilibration steps followed by $10^6$ production steps. The same simulation lengths are used for the EAM model when comparing the FD results obtained using the conventional and HMA ensemble-averaging estimators (Figs.~\ref{fig:allPropsT} and~\ref{fig:errratio}). However, for comparisons between the analytical and FD approaches (Figs.~\ref{fig:diff_T} and~\ref{fig:step_size}), $10\times$ shorter EAM simulations are used ($10^4$ equilibration and $10^5$ production steps), which still provide adequate statistics. This reduction is necessary because the analytical estimators require computationally expensive Hessian evaluations, taking approximately 70 hours for both the conventional and HMA approaches.

Both systems are modeled as face-centered-cubic (fcc) crystals comprising $N=864$ atoms in a cubic simulation cell with periodic boundary conditions. The LJ system is simulated at a reduced number density of $\rho=1.0$ (LJ units), corresponding to a box length of $L\approx 9.52$ (LJ units). For the EAM copper system, the number density is $\rho=0.08502~{\rm \AA}^{-3}$, corresponding to $L\approx 21.66~{\rm \AA}$. The temperature ranges are $T=0.1$--$1.0$ (LJ units) for the LJ system and $T=100$--$1000$ K for the EAM system.

All FD derivatives are evaluated using a universal step size of $\epsilon_\beta=\epsilon_V=h=10^{-4}$. This value provides a good compromise between truncation and round-off errors for both models, as demonstrated in Sec.~\ref{sec:step_size}.

Statistical uncertainties are estimated using block averaging, with the simulation data divided into 100 blocks. The block size is chosen to ensure negligible autocorrelation between adjacent blocks. Reported uncertainties correspond to 68\% confidence intervals. The uncertainties in $U$ and $P$ are calculated as the standard errors of the means. For $C_V$, $B_T$, and $\gamma_V$, which involve products and squares of ensemble averages, uncertainties are estimated using the uncertainty propagation approach, as detailed in Appendix~\ref{apdx:errCv}.

The two input parameters ($g^V$ and $g^{VV}$) required by both the standard HMA and FD-HMA approaches are calculated using lattice dynamics for both the LJ and EAM crystals, with the same model parameters used in the corresponding simulations. Specifically, we determine the force constant $k$ associated with an effective quasi-Einstein crystal model of the real crystal using the displacement-based approach described in the Appendix of Ref.~\cite{moustafa2022r}. In this approach, the effective force constant is obtained from the mean-square displacement, $\langle u^2\rangle$, which can be expressed in terms of the vibrational frequencies, $\omega$, as
\begin{equation}
k = \frac{3k_{\rm B}T}{\left\langle u^2 \right\rangle} = 3\left(\frac{1}{mN} \sum_{\substack{{\bf k}s\\{\bf k}\neq 0}} \frac{1}{\omega^2\left({\bf k}s\right)} \right)^{-1}.
\end{equation}
Here, $m$ is the atomic mass, ${\bf k}$ is the wave vector, $s$ is the phonon branch index, and $\omega({\bf k}s)$ is the corresponding phonon frequency. The ${\bf k}=0$ translational modes are excluded from the summation.

\section{Results and Discussion}

\subsection{Accuracy of finite differences }

\begin{figure*}
\centering
\includegraphics[width=0.9\textwidth]{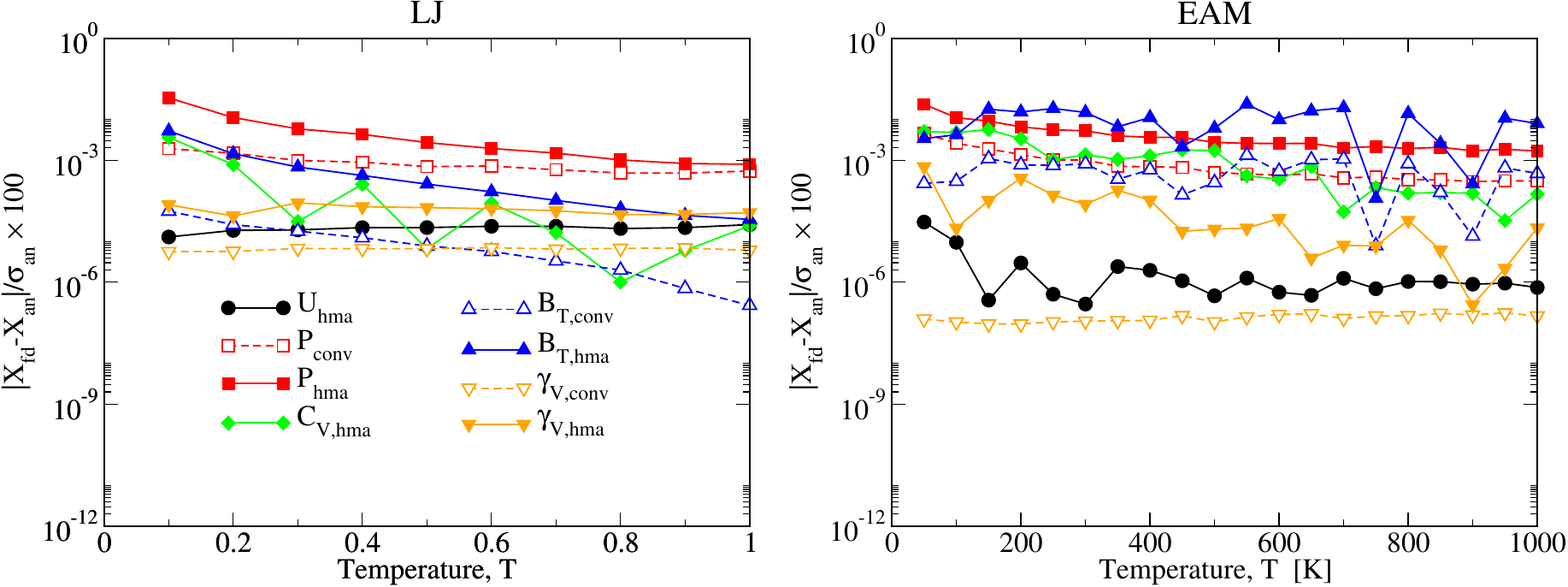}
\caption{Accuracy of the finite-difference evaluation of thermodynamic properties relative to their analytical counterparts for the LJ (left) and EAM (right) systems. The absolute differences, expressed as percentages of the statistical uncertainties of the analytical results, are shown as a function of temperature for properties evaluated using the conventional (dashed lines, open symbols) and HMA (solid lines, filled symbols) approaches.}
\label{fig:diff_T}
\end{figure*}

We begin by comparing the accuracy of the FD implementations of the harmonically mapped (FD-HMA) and conventional (FD-Conv) ensemble-averaging approaches, as shown in Fig.~\ref{fig:diff_T} for both the LJ and EAM models. Since the conventional ensemble-average expressions for $U$ and $C_V$ do not involve finite differences (see Eq.~\ref{eq:props-conv}), no corresponding data are available. For each method, the results are presented as differences between the FD estimates ($X_{\rm fd}$) and those obtained using the corresponding analytical derivative approach ($X_{\rm an}$), normalized by the associated statistical uncertainties ($\sigma_{\rm an}$). To isolate FD errors from statistical fluctuations, all methods are carried out within the same MD simulation.

Although the relative errors vary with the model, thermodynamic property, temperature, and averaging approach, they remain consistently several orders of magnitude smaller than the corresponding statistical uncertainties. In particular, the errors are below $0.1\%$ throughout the entire temperature range considered. This demonstrates the high accuracy of the FD implementation for both representative pairwise and many-body interaction models. Thus, the FD approach provides a reliable and accurate alternative to analytical differentiation, while avoiding the potentially computationally demanding evaluation of interatomic forces and Hessians.

\subsection{Sensitivity to finite-difference step size $h$}
\label{sec:step_size}
\begin{figure*}
\centering
\includegraphics[width=0.9\textwidth]{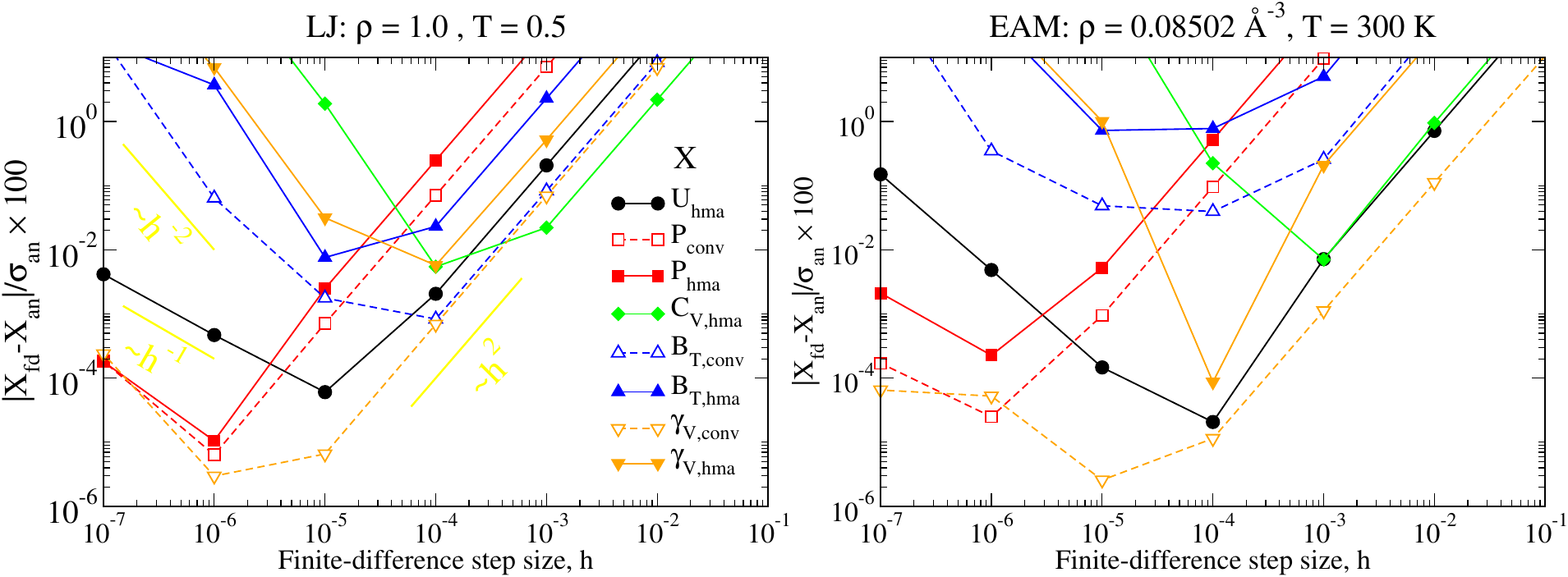}
\caption{Relative accuracy of the finite-difference evaluation of thermodynamic properties as a function of the finite-difference step size $h$ for the LJ (left) and EAM (right) systems. Results are shown for properties evaluated using the conventional (dashed lines, open symbols) and HMA (solid lines, filled symbols) approaches. The yellow guide lines indicate the asymptotic power-law scaling of the round-off ($\propto h^{-1}$ and $\propto h^{-2}$) and truncation ($\propto h^2$) errors.}
\label{fig:step_size}
\end{figure*}

The FD results presented above were obtained using a step size of $h = 10^{-4}$. To assess the sensitivity of the numerical derivatives to this choice, Fig.~\ref{fig:step_size} shows the dependence of the relative accuracy metric, defined in the previous section, on the step size \(h\). Representative temperatures are selected for the LJ and EAM models; however, the observed behavior remains qualitatively similar at other thermodynamic state points.

In both LJ and EAM cases, the error exhibits a typical V-shaped dependence on $h$, reflecting the competition between round-off and truncation errors, which dominate at small and large values of $h$, respectively. The right-hand branch of the V-shape increases as $h^2$, consistent with the expected $\mathcal{O}(h^2)$ truncation error of the central-difference approximations for both first and second derivatives. In contrast, the left-hand branch scales as $1/h$ for properties involving only first derivatives ($P$ and $\gamma_V$ in the conventional approach, and $U$ and $P$ in the HMA approach), whereas it scales as $1/h^2$ for properties involving second derivatives ($B_T$ in the conventional approach, and $C_V$, $B_T$, and $\gamma_V$ in the HMA approach). Consequently, the optimal step size is smaller for first-derivative properties than for second-derivative properties, with typical values of approximately $10^{-6}$--$10^{-5}$ and $10^{-5}$--$10^{-4}$, respectively.

Despite these differences in their optimal step sizes, a wide range of $h=10^{-5}$--$10^{-3}$ provides a reliable compromise across all evaluated properties and ensemble-averaging approaches, with relative inaccuracies below approximately $1\%$. The same behavior is observed at other thermodynamic state points (not shown). Therefore, the choice of $\epsilon_\beta=\epsilon_V=h=10^{-4}$ adopted in this work provides a robust and sufficiently accurate universal choice.

\subsection{Thermodynamic properties in the finite-difference approach }
\begin{figure}
\centering
\includegraphics[width=0.5\textwidth]{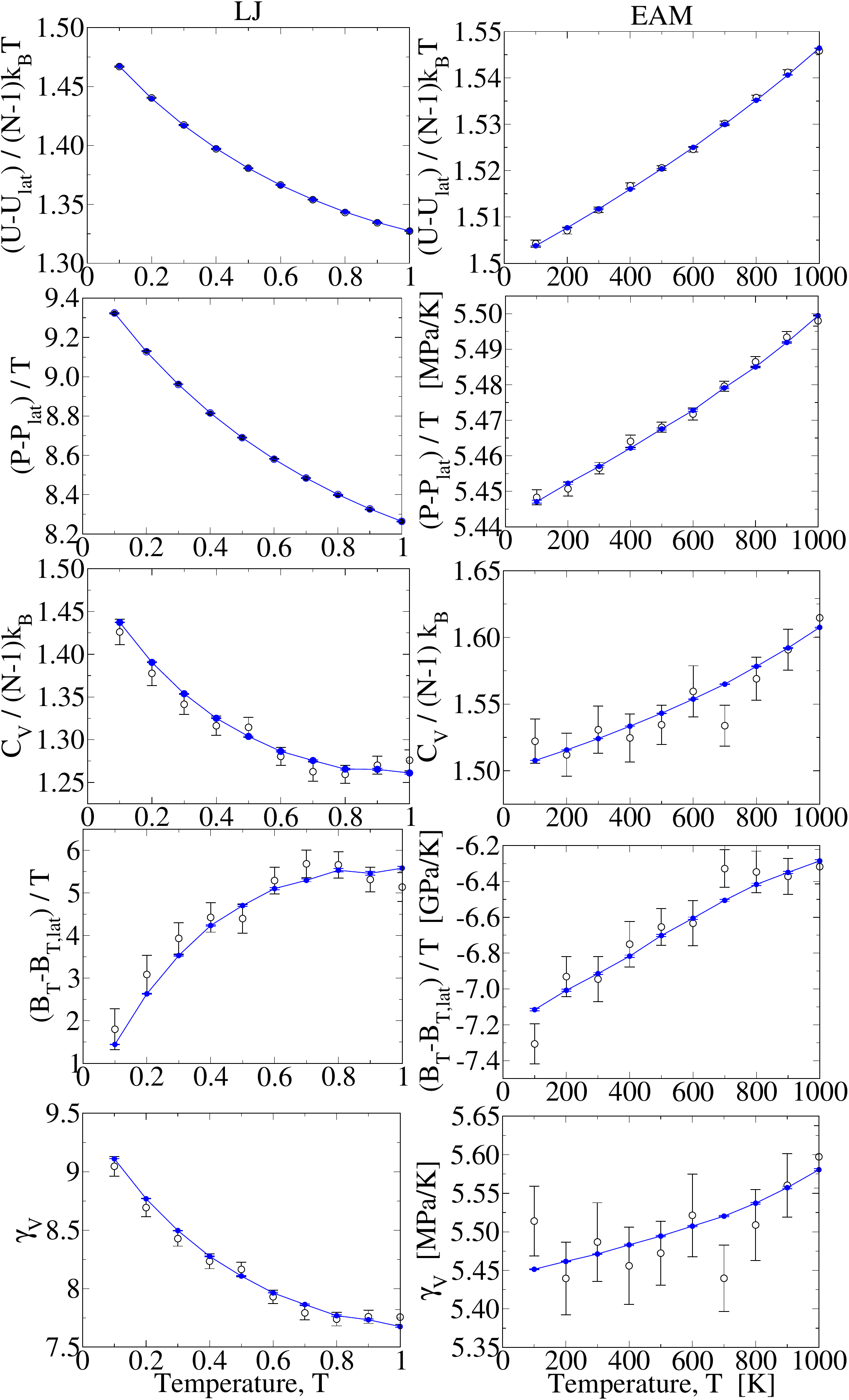}
\caption{Temperature dependence of the configurational contributions to the thermodynamic properties, calculated using the FD approaches for the LJ (left) and EAM (right) models. Conventional FD results are represented by open symbols, while FD-HMA results are represented by blue filled symbols connected by solid lines. The value of the top four rows at $T=0$ represent the harmonic contribution to the given normalized property. Error bars represent 68\% confidence intervals.}
\label{fig:allPropsT}
\end{figure}

Having established the accuracy of the FD-HMA approach, we now use it to determine the temperature dependence of the thermodynamic properties and quantify the variance reduction it provides relative to the FD implementation of the conventional ensemble average approach. Figure~\ref{fig:allPropsT} shows the temperature dependence of the five thermodynamic properties for the LJ (left) and EAM (right) models, using both ensemble average methods. 

We plot the thermal (off-lattice) contributions to $U$, $P$, and $B_T$, normalized by temperature. This representation exhibits less temperature-dependent variation than the raw data, thereby facilitating a clearer comparison between the HMA and conventional ensemble-averaging approaches. In contrast, the raw $C_V$ and $\gamma_V$ data are shown because their temperature dependences are sufficiently clear. For both the LJ and EAM models, the thermodynamic properties obtained using the two ensemble-averaging approaches are statistically consistent over the entire temperature range considered.

The harmonic contribution to the energy is $\frac32(N-1)k_{\rm B} T$ and, hence, $(U-U_{\rm lat})/(N-1)k_{\rm B}$ consists of harmonic ($3/2$ at $T=0$) and anharmonic contributions. Again, the $3(N-1)$ factor represents the available degrees of freedom. Hence, the difference of this thermal contribution from the value at $T=0$ is proportional to the anharmonic contribution. The top row of Fig.~\ref{fig:allPropsT} then reveals negative anharmonicity for LJ and positive anharmonicity for EAM, respectively. This difference is also manifested in the temperature dependence of the molar heat capacity, normalized by $k_{\rm B}$. Both quantities approach the expected $3/2$ value in the $T\to 0$ limit, for both intermolecular models.

The harmonic contribution to the pressure is proportional to temperature. Consequently, the thermal pressure data in Fig.~\ref{fig:allPropsT} (second row) also reveal negative anharmonicity for the LJ model and positive anharmonicity for the EAM model. This behavior is also reflected in the temperature dependence of $\gamma_V$ (bottom row), which decreases with increasing $T$ for the LJ model but increases for the EAM model. As $T\to 0$, both quantities approach the same limiting value, $\lim_{T\to 0} P_{\rm harmonic}/T$.

\begin{figure}
\centering
\includegraphics[width=0.5\textwidth]{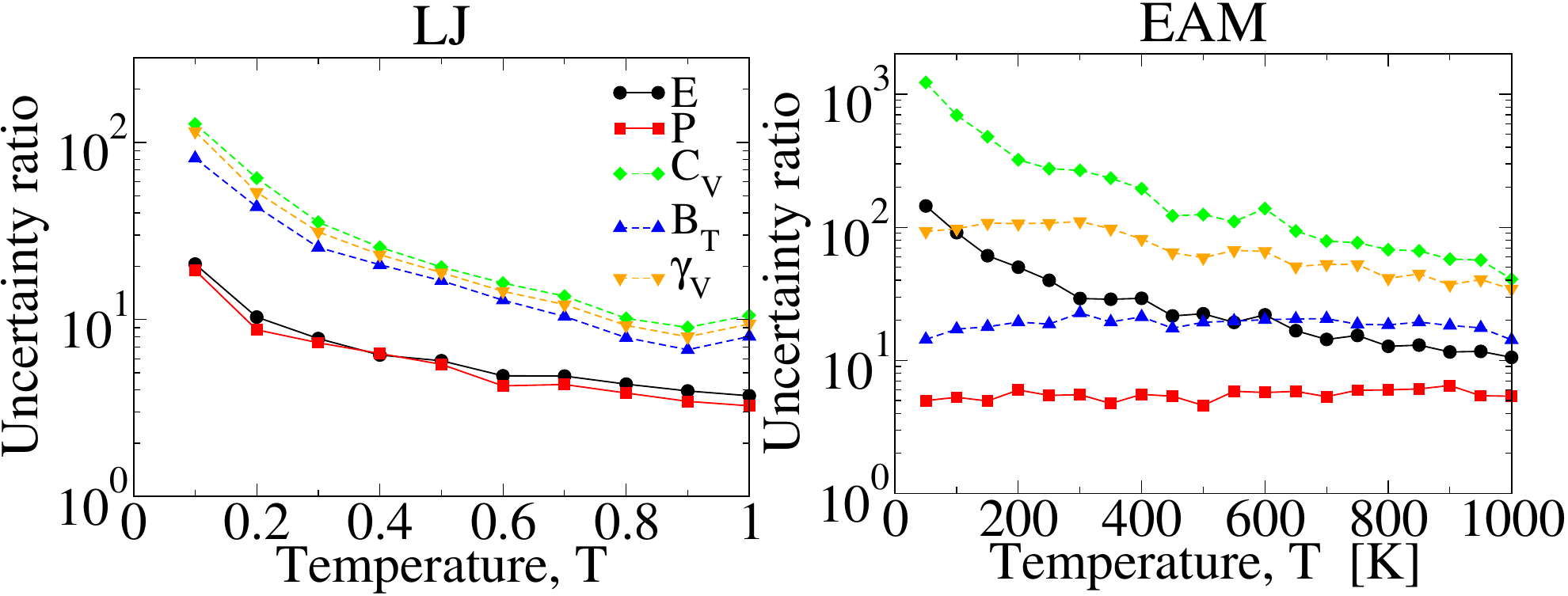}
\caption{Temperature dependence of the uncertainty ratio (conventional/HMA) for the five thermodynamic properties shown in Fig.~\ref{fig:allPropsT}, calculated using the finite-difference approach.}
\label{fig:errratio}
\end{figure}

The HMA results for all five thermodynamic properties are substantially more precise than their conventional counterparts for both the LJ and EAM models. This observation is consistent with previous HMA studies that employed analytical derivatives of the potential energy~\cite{moustafa2015v}. The extent of the variance reduction is quantified in Fig.~\ref{fig:errratio}, which shows the ratio of the uncertainties obtained using the conventional and HMA approaches. The improvement in precision ranges from approximately $3\times$ to $1000\times$, depending on the model, thermodynamic property, and temperature. This translates into a substantial computational speedup: assuming equal computational costs per ensemble-averaging sample, the speedup in CPU time required to achieve the same statistical precision is given by the square of the uncertainty ratio. For the LJ model, the improvement is generally comparable for properties involving first ($U$ and $P$) and second ($C_V$, $B_T$, and $\gamma_V$) derivatives, although the latter exhibit somewhat greater variance reduction. In contrast, the EAM results show a much stronger dependence on the thermodynamic property, with highest improvement for $C_V$ and lowest improvement for $P$.

 \section{CONCLUSIONS}

We have presented a finite-difference (FD) implementation of the harmonically mapped averaging (HMA) method for efficiently calculating bulk thermodynamic properties of classical crystals using molecular simulations. The method provides an alternative to the original analytical-derivative-based HMA formulation~\cite{moustafa2015v,moustafa2022r}, replacing analytical energy derivatives with finite differences evaluated at two perturbed states whose coordinates are mapped according to a reference quasi-harmonic Einstein crystal.

We demonstrate the applicability of FD-HMA to both pairwise (LJ) and many-body (EAM) interaction models for computing the internal energy, pressure, isochoric heat capacity, isothermal bulk modulus, and thermal pressure coefficient. The results show excellent agreement between FD-HMA and the original HMA approach, with discrepancies below $0.1\%$ of the corresponding statistical uncertainties.

The main advantages of the FD-HMA approach can be summarized as follows:

\begin{enumerate}
\item No explicit force or Hessian calculations: The FD-HMA method requires only potential-energy evaluations of the current configuration and two perturbed configurations. This eliminates the need for explicit force and Hessian evaluations in calculating the thermodynamic estimators, which can be particularly advantageous for complex interatomic potentials such as EAM and first-principles DFT models.
\item Universality: The FD-HMA formulation is independent of the underlying interatomic potential, making it readily transferable across different force fields and energy-based simulation frameworks.
\item Simplicity: The implementation relies on straightforward central finite-difference expressions and can therefore be incorporated into existing simulation codes (e.g., LAMMPS and VASP) without requiring access to analytical derivatives of the potential energy.
\item Finite-difference step-size robustness: FD-HMA maintains high accuracy over a broad range of finite-difference step sizes. For $h=10^{-5}$--$10^{-3}$, the relative inaccuracies remain below approximately $1\%$ of the corresponding statistical uncertainties, indicating limited sensitivity to the choice of step size within this range.
\end{enumerate}

Moreover, similar to the original HMA approach, FD-HMA provides substantial improvements in statistical precision over conventional ensemble averaging. The uncertainty reductions range from approximately $3\times$ to $1000\times$, depending on the interaction model, thermodynamic property, and temperature. These improvements translate into substantial computational CPU speedups for achieving a given level of statistical precision.

Overall, FD-HMA combines the statistical advantages of harmonic mapping with the generality and simplicity of energy-based finite differences without sacrificing accuracy. By eliminating the need for analytical force and Hessian calculations in evaluating the thermodynamic estimators, the method offers a practical route to extending HMA to a broader range of interatomic potentials and energy-based simulation frameworks, including complex first-principles approaches.

\begin{acknowledgments}
Computational resources were provided by the Center for Computational Research (CCR) at the University at Buffalo. The author gratefully acknowledges Andrew J. Schultz for valuable discussions during this work.
\end{acknowledgments}

\newpage

 \appendix

\section{TRUNCATION ERROR}
\label{apdx:trunc}
To assess the truncation errors associated with the finite-difference approximations, we expand the potential energy about the reference configuration $x$, evaluated at the perturbed configurations $x(\pm\epsilon_\nu)$. Defining the corresponding coordinate displacements as $\Delta x_{\pm}=x(\pm\epsilon_\nu)-x$, the Taylor expansions are
\begin{subequations}
\begin{align}
U(x(+\epsilon_\nu)) &= U(x) + \frac{\partial U}{\partial x} \Delta x_+
 + \frac{1}{2} \frac{\partial^2 U}{\partial x^2} \Delta x_+^2 + \dots,\\
U(x(-\epsilon_\nu)) &= U(x) + \frac{\partial U}{\partial x} \Delta x_-
 + \frac{1}{2} \frac{\partial^2 U}{\partial x^2} \Delta x_-^2 + \dots, 
\end{align}
\end{subequations}
Substituting these expansions into the central finite-difference expressions for the first and second derivatives gives
\begin{subequations}
\begin{align}
\frac{D U(x(\epsilon_\nu))}{D \epsilon_\nu} 
&\approx \frac{U(x(+\epsilon_\nu)) - U(x(-\epsilon_\nu))}{2\epsilon_\nu} \\
 &= \frac{\partial U}{\partial x} \frac{\Delta x_+ - \Delta x_-}{2\epsilon_\nu}    
 +\frac{1}{2} \frac{\partial^2 U}{\partial x^2} \frac{\Delta x_+^2 - \Delta x_-^2}{2\epsilon_\nu} + \dots,
 \\
 \frac{D^2 U(x(\epsilon_\nu))}{D\epsilon_\nu^2}
&\approx
\frac{U(x(+\epsilon_\nu))-2U(x)
+U(x(-\epsilon_\nu))}
{\epsilon_\nu^2}
\nonumber\\
&=
\frac{\partial U}{\partial x}
\frac{\Delta x_++\Delta x_-}{\epsilon_\nu^2}
\nonumber +
\frac{1}{2}\frac{\partial^2 U}{\partial x^2}
\frac{\Delta x_+^2+\Delta x_-^2}{\epsilon_\nu^2}
+\cdots.
\end{align}
\end{subequations}

The coordinate displacements can themselves be expanded in powers of the perturbation parameter as
\[
\Delta x_{\pm}
=\pm\dot{x}\epsilon_\nu
+\frac{1}{2}\ddot{x}\epsilon_\nu^2,
\]
where dots denote derivatives with respect to $\epsilon_\nu$, evaluated at $\epsilon_\nu=0$. Substituting this expansion into the finite-difference expressions yields
\begin{align}
\frac{D U(x(\epsilon_\nu))}{D\epsilon_\nu}
&=
\frac{\partial U}{\partial x}\dot{x}
+\mathcal O(\epsilon_\nu^2),
\\
\frac{D^2 U(x(\epsilon_\nu))}{D\epsilon_\nu^2}
&=
\frac{\partial U}{\partial x}\ddot{x}
+
\frac{\partial^2 U}{\partial x^2}\dot{x}^2
+
\mathcal O(\epsilon_\nu^2).
\end{align}
Thus, both central finite-difference approximations exhibit second-order truncation errors, with deviations from the corresponding analytical derivatives scaling as $\epsilon_\nu^2$.

\section{UNCERTAINTY IN SECOND-DERIVATIVE PROPERTIES}
\label{apdx:errCv}
The second-derivative properties ($C_V$, $B_T$, and $\gamma_V$) can generally be expressed in the form
\begin{align}
Q &= \bar{x}+\bar{y}\bar{z},
\end{align}
where $\bar{x}$, $\bar{y}$, and $\bar{z}$ denote ensemble averages of the corresponding configuration-dependent quantities. For $C_V$ and $B_T$, the quantities $x$ and $z$ are identical, whereas they represent distinct quantities in the expression for $\gamma_V$.

The variance of this estimator is
\begin{align}
\sigma_Q^2
&= \operatorname{var}(\bar{x}+\bar{y}\bar{z}) \nonumber\\
&= \operatorname{var}(\bar{x})
+\operatorname{var}(\bar{y}\bar{z})
+2\operatorname{cov}(\bar{x},\bar{y}\bar{z}).
\end{align}
Using a first-order Taylor expansion of $Q$ about the mean values of $\bar{x}$, $\bar{y}$, and $\bar{z}$, the variance can be approximated as
\begin{align}
\sigma_Q^2 \approx {}&
\sigma_{\bar x}^2
+\langle\bar z\rangle^2\sigma_{\bar y}^2
+\langle\bar y\rangle^2\sigma_{\bar z}^2 \nonumber\\
&+2\langle\bar z\rangle
\operatorname{cov}(\bar x,\bar y)
+2\langle\bar y\rangle
\operatorname{cov}(\bar x,\bar z) \nonumber\\
&+2\langle\bar y\rangle\langle\bar z\rangle
\operatorname{cov}(\bar y,\bar z),
\end{align}
where $\sigma_{\bar x}^2$, $\sigma_{\bar y}^2$, and $\sigma_{\bar z}^2$ denote the variances of the corresponding ensemble averages. Expressing the covariances in terms of correlation coefficients gives
\begin{align}
\sigma_Q^2 \approx {}&
\sigma_{\bar{x}}^2
+\langle\bar{z}\rangle^2\sigma_{\bar{y}}^2
+\langle\bar{y}\rangle^2\sigma_{\bar{z}}^2 \nonumber\\
&+2\langle\bar{z}\rangle
\sigma_{\bar{x}}\sigma_{\bar{y}}\rho_{\bar{x},\bar{y}}
+2\langle\bar{y}\rangle
\sigma_{\bar{x}}\sigma_{\bar{z}}\rho_{\bar{x},\bar{z}} \nonumber\\
&+2\langle\bar{y}\rangle\langle\bar{z}\rangle
\sigma_{\bar{y}}\sigma_{\bar{z}}\rho_{\bar{y},\bar{z}},
\end{align}
where $\rho_{\bar{x},\bar{y}}$, $\rho_{\bar{x},\bar{z}}$, and $\rho_{\bar{y},\bar{z}}$ are the corresponding correlation coefficients.

In practice, the ensemble averages and their uncertainties are estimated using block averaging. Assuming that the simulation trajectory is divided into $M$ statistically independent blocks, the ensemble averages are estimated as $\bar x = \frac{1}{M}\sum_{i=1}^M x_i$, with analogous expressions for $\bar{y}$ and $\bar{z}$, where $x_i$, $y_i$, and $z_i$ denote the averages within block $i$. The variances and covariances of these sample means are related to those of the individual block averages by
\begin{align}
  \sigma_{\bar x}^2 &= \frac{\sigma_x^2}{M}, \quad \operatorname{cov}(\bar x,\bar y)
= \frac{\operatorname{cov}(x,y)}{M},
\end{align}
with analogous relations for the other variances and covariances. Consequently, averaging over statistically independent blocks does not change the correlation coefficients; for example, $\rho_{\bar{x},\bar{y}}=\rho_{x,y}$. Thus, the correlation coefficients can be calculated directly from the block samples.

Importantly, the independence assumption applies to successive blocks, whereas correlations among $x_i$, $y_i$, and $z_i$ within the same block are retained. Substituting the block-averaging relations into the variance expression and approximating the ensemble means by their corresponding sample means yields
\begin{align}
\sigma_Q^2 \approx \frac{1}{M}\Big[&
\sigma_x^2
+\bar{z}^2\sigma_y^2
+\bar{y}^2\sigma_z^2 \nonumber\\
&+2\bar{z}\sigma_x\sigma_y\rho_{x,y}
+2\bar{y}\sigma_x\sigma_z\rho_{x,z} \nonumber\\
&+2\bar{y}\bar{z}\sigma_y\sigma_z\rho_{y,z}
\Big],
\end{align}
where $\sigma_x^2$, $\sigma_y^2$, and $\sigma_z^2$ are the variances of the block averages, and $\rho_{x,y}$, $\rho_{x,z}$, and $\rho_{y,z}$ are their corresponding correlation coefficients.

\section{ANALYTIC EXPRESSIONS OF THE HARMONICALLY MAPPED AVERAGING}

This Appendix summarizes the analytical expressions for the thermodynamic properties evaluated using conventional ensemble averaging and the HMA formulation. These expressions provide the analytical reference estimators used to assess the accuracy of their finite-difference counterparts.

\subsection*{Conventional ensemble averaging}
For a system with pairwise interactions, the conventional ensemble-averaging expressions for the thermodynamic properties are:
\begin{subequations}
\begin{align}
U &=\left\langle \sum_{i<j} u(r_{ij})\right\rangle,\\
P &=  \rho k_{\rm B}T + \frac{1}{3V} \left\langle \sum_{i<j}   {\bf F}_{ij} \cdot   {\bf r}_{ij} \right\rangle \\
\frac{C_V}{k_{\rm B}} &= \beta^2  \; {\rm Var} \left(\left[U\right]\right),\\
B_T  &=  \rho k_{\rm B}T + \frac{1}{9V} \left\langle  \sum_{i<j}  {{\bf r}}_{ij}  \cdot { {\phi}}_{ij}   \cdot {{\bf r}}_{ij}
  + 2 {\bf F}_{ij} \cdot   {\bf r}_{ij} \right\rangle   -   \frac{V}{k_{\rm B}T} {\rm Var}\left( [P] \right)  \\
 T \gamma_{V} &=  \rho k_{\rm B}T +  \frac{1}{k_{\rm B}T} {\rm Cov}\left(  {[U]}, {[P]} \right)  
\end{align}
\end{subequations}
Here, $r_{ij}=|{\bf r}_{ij}|$, where ${\bf r}_{ij}={\bf r}_i-{\bf r}_j$ is the separation vector between particles $i$ and $j$, and $u(r_{ij})$ is their pair potential. The pair force is ${\bf F}_{ij}=-\nabla_{{\bf r}_i}u(r_{ij})$, and ${\boldsymbol{\phi}}_{ij}=\nabla_{{\bf r}_{ij}}\nabla_{{\bf r}_{ij}}u(r_{ij})$ is the Hessian of the pair potential. 

\subsection*{Harmonically mapped averaging}
In the HMA formulation, an Einstein crystal is introduced as a harmonic reference system to account for vibrational contributions around the reference crystal structure. The resulting estimators involve particle displacements from the reference configuration, in addition to interparticle forces and potential Hessians. The corresponding expressions are:
\begin{subequations}
\begin{align}
U &= \frac{3}{2\beta} \left(N-1\right)  + \left\langle \sum_{i<j} u(r_{ij}) + \frac{1}{2} {\bf F}_{ij} \cdot  \Delta {\bf r}_{ij} \right\rangle  - U_{\rm lat}, \\
P &= 3\frac{N-1}{\beta V}  g^V
+ \frac{1}{V} \left\langle \sum_{i<j} \frac{1}{3} {\bf F}_{ij} \cdot {\bf r}_{ij}
  + m^V {\bf F}_{ij} \cdot  \Delta {\bf r}_{ij}   \right\rangle + P_{\rm CM},\\
\frac{C_V}{k_{\rm B}} &= \frac{3}{2} (N-1) + \beta^2 {\rm Var}\left(\left[U\right]\right), \nonumber\\
&- \frac{\beta}{4} \left\langle \sum_{i<j} {\bf F}_{ij} \cdot \Delta  {\bf r}_{ij} 
+   \Delta {{\bf r}}_{ij}  \cdot {\boldsymbol{\phi}}_{ij}   \cdot\Delta {{\bf r}}_{ij}
\right\rangle , \\
B_T  &=  - 3 \frac{(N-1)}{\beta V}  g^{VV}  -   \frac{V}{k_{\rm B}T} {\rm Var}\left( [P] \right) 
+B_{\rm CM}\nonumber\\
   &+ \frac{1}{V} \left\langle  \sum_{i<j}
  \frac{1}{9} {{\bf r}}_{ij}  \cdot { {\phi}}_{ij}   \cdot {{\bf r}}_{ij}
  +\frac{2}{9} {\bf F}_{ij} \cdot   {\bf r}_{ij}
   -  m^{VV} {\bf F}_{ij}   \cdot \Delta {{\bf r}}_{ij}  \right\rangle \nonumber\\
&+ \frac{1}{V} \left\langle \left(m^V\right)^2 \Delta {{\bf r}}_{ij}  \cdot { {\phi}}_{ij}   \cdot \Delta {{\bf r}}_{ij} 
 + \frac{2}{3} m^V {\bf r}_{ij} \cdot { {\phi}}_{ij}  \cdot  \Delta {\bf r}_{ij} \right\rangle , \\
 T \gamma_{V} &= 3\rho k_{\rm B}T g^V +  \beta {\rm Cov}\left(  [U] ,     [P] \right) \nonumber\\
 &+\frac{1}{2V} \left\langle \sum_{i<j} 
 g^V {{\bf  F}}_{ij}  \cdot \Delta {{\bf r}}_{ij} \right\rangle\nonumber\\
 &-\frac{1}{2V} \left\langle \sum_{i<j} 
  m^V \Delta {{\bf r}}_{ij} \cdot {{  \phi}}_{ij}   \cdot\Delta {{\bf r}}_{ij}
+   \frac{1}{3} {\bf r}_{ij}  \cdot { {\phi}}_{ij}  \cdot  \Delta {\bf r}_{ij} \right\rangle ,
  \end{align}
\end{subequations}
where $P_{\rm CM}=B_{\rm CM}=\frac{k_{\rm B} T}{V}$ are the center-of mass contributions. Here, $\Delta{\bf r}_{ij}={\bf r}_{ij}-{\bf r}_{ij}^{\rm lat}$ is the deviation of the pair separation vector from its reference lattice value, ${\bf r}_{ij}^{\rm lat}$. The quantities $g^V$ and $g^{VV}$ are the first and second volume derivatives of the harmonic reference contribution, evaluated at $\epsilon_V=0$ as defined in the main text. The auxiliary coefficients
\begin{equation}
m^V = g^V-\frac{1}{3},
\qquad
m^{VV}=g^{VV}+(g^V)^2+\frac{2}{9}
\end{equation}
arise from the volume dependence of the mapping. Finally, $U_{\rm lat}$ and $P_{\rm CM}$ denote the lattice-energy and center-of-mass corrections, respectively. All other quantities follow the definitions given for conventional ensemble averaging.

\bibliography{main}
\end{document}